\documentclass[11pt]{article}

\usepackage{times}
\usepackage{verbatim}
\usepackage{amsthm,amsfonts,amsmath,amssymb,epsfig,color,float,graphicx,verbatim, enumitem}

\def\nnewcolor{0}

\ifnum\nnewcolor=1
\DeclareRobustCommand{\new}[1]{\begingroup\color{red}#1\endgroup}
\fi
\ifnum\nnewcolor=0
\DeclareRobustCommand{\new}[1]{#1}
\fi

\ifnum\nnewcolor=1

\fi
\ifnum\nnewcolor=0

\fi

\newif\ifhyper\IfFileExists{hyperref.sty}{\hypertrue}{\hyperfalse}
\hypertrue
\ifhyper\usepackage{hyperref}\fi
\ifnum\nnewcolor=1
  \newcommand{\redstart}{\begingroup\color{red}}
  \newcommand{\redstop}{\endgroup}
  
  \hypersetup{hidelinks}
\else
  \newcommand{\redstart}{}
  \newcommand{\redstop}{}
  
\fi
\makeatletter
\renewcommand{\section}{\@startsection{section}{1}{0pt}{-12pt}{5pt}{\large\bf}}
\makeatother

\newcommand{\R}{{\mathbb{R}}}

\newcommand{\poly}{\mathrm{poly}}

\newcommand{\eps}{\epsilon}

\newcommand{\E}{{\bf E}}

\newcommand{\pr}{\mathbf{Pr}}

\IfFileExists{ot2enc.def}{%
\usepackage[OT2,T1]{fontenc}
\DeclareSymbolFont{cyrletters}{OT2}{wncyr}{m}{n}
\DeclareMathSymbol{\Sha}{\mathalpha}{cyrletters}{"58}
}{\usepackage[T1]{fontenc}}

\newtheorem{theorem}{Theorem}
\newtheorem{lemma}[theorem]{Lemma}
\newtheorem{proposition}[theorem]{Proposition}
\newtheorem{corollary}[theorem]{Corollary}

\theoremstyle{definition}
\newtheorem{definition}[theorem]{Definition}

\usepackage{graphicx} % Required for inserting images

\title{Near-Optimal Independence for Fooling Gaussian PTFs}

\author{
Ilias Diakonikolas\thanks{Supported by NSF Award CCF-2611926  
and a Guggenheim Fellowship.}\\
University of Wisconsin-Madison\\
\texttt{ilias@cs.wisc.edu}
\and
Daniel M. Kane\thanks{Supported by NSF Award CCF-1553288 (CAREER) and NSF Award CCF-2611928.}\\
University of California, San Diego\\
{\tt dakane@cs.ucsd.edu}\\
}

\begin{document}

\maketitle

\begin{abstract}
We prove that $M$-wise independent standard Gaussians
$\eps$-fool any degree-$k$ polynomial threshold function for
$M = \widetilde{O}(k^2/\eps^2)$.
This improves on the $O_k(\eps^{-4k \cdot 7^k})$ bound of the second author
(CCC 2011) and matches, up to logarithmic factors, the bound conjectured
in that work. In fact, the only property of $M$-wise independence that we use
is that the input distribution agrees with the standard Gaussian
on all moments of total degree at most $M$. 
Since fooling a class of functions via moment matching is equivalent
to the existence of sandwiching polynomials, our technique implicitly
constructs such polynomials.

Our proof is conceptually simple and combines a strong
anticoncentration bound for polynomials of Gaussians with
a smoothing technique based on the Ornstein--Uhlenbeck (OU)
wave operator. In more detail, 
we average the OU wave operator over a
suitably chosen random time $U$.
If the characteristic function of $U$ has compact support,
the resulting operator maps indicators of measurable sets
to low-degree polynomials. 
For our choice of $U$, applying this operator to the indicator functions of sets
on which strong anticoncentration holds gives polynomials
that approximate the threshold function well, except in
regions of relatively small mass, and form the basis of
our construction.
\end{abstract}

\setcounter{page}{0}

\thispagestyle{empty}

\newpage

\section{Introduction}

We study the power of bounded independence to fool
polynomial threshold functions (PTFs) under the Gaussian distribution.
A degree-$k$ PTF is a Boolean function $f:\R^n \to \{0,1\}$ of the form
$f(x) = \mathbf{1}\{p(x)>0\}$, where $p:\R^n \to \R$ is a real polynomial
of degree at most $k$. Degree-$1$ PTFs are also known as linear threshold
functions (LTFs) or halfspaces.

Let $G=(G_1,\ldots,G_n)$ be a vector of independent standard Gaussians.
We say that a random vector $X=(X_1,\ldots,X_n)$ \emph{$\eps$-fools} $f$ if
$
    \left| \E[f(X)] - \E[f(G)] \right| \leq \eps \;.
$
Recall that $X_1,\ldots,X_n$ are \emph{$M$-wise independent} if every
subcollection of at most $M$ of these random variables is independent.
The question we study is the following.
\begin{center}
\emph{How large must $M=M(k,\eps)$ be in order for every vector of\\
$M$-wise independent standard Gaussians to $\eps$-fool all degree-$k$ PTFs?}
\end{center}
The analogous question under the uniform distribution on the Boolean hypercube was studied 
in~\cite{DGJSV10}. Following earlier work of~\cite{BGGP07} for the majority function,
\cite{DGJSV10} showed that
$\widetilde{O}(1/\eps^2)$-wise independence suffices to $\eps$-fool
Boolean halfspaces. \cite{DKN10} subsequently showed that
$\widetilde{O}(1/\eps^9)$-wise independence suffices for degree-$2$ PTFs
over the hypercube. In the Gaussian setting, the corresponding bounds
obtained in~\cite{DKN10} are $O(1/\eps^2)$ for halfspaces and
$O(1/\eps^8)$ for degree-$2$ PTFs.

For general degree $k$, the second author~\cite{Kan11ind} showed that
$M=O_k(\eps^{-4k\cdot 7^k})$ suffices in the Gaussian setting.
While this bound is independent of $n$, the exponent of $1/\eps$ is
exponential in $k$. In the same work, the second author conjectured
that $M=O(k^2/\eps^2)$ suffices, and left open the problem of obtaining
even a bound of the form $O_k(\eps^{-\poly(k)})$.
The question of determining the optimal $M$ was also posed in
O'Donnell's list of open problems in analysis of Boolean functions~\cite{OD12}.

To give some intuition, we consider the special
case that $p(x)=q(w\cdot x)$, where $q$ is a univariate polynomial
of degree $k$. Since $q$ has at most $k$ real roots, the set of values
of $w\cdot x$ for which $f(x)=1$ is a union of at most $k+1$ intervals.
Consequently, it suffices to fool halfspaces to error $\eps/(2(k+1))$, 
which can be achieved with $O(k^2/\eps^2)$-wise independence (see, e.g.,~\cite{DKN10}).

\vspace{-0.3cm}

\subsection{Our Result}
We show that, up to logarithmic factors, the above special case is
the worst case.

\begin{theorem}[Main Result]\label{thm:main-inf}
For any positive integer $k$ and $\eps \in (0, 1)$, there exists an
$M=\widetilde{O}(k^2/\eps^2)$ such that any vector $X=(X_1,\ldots,X_n)$
of $M$-wise independent standard Gaussians $\eps$-fools every
degree-$k$ PTF on $\R^n$.
\end{theorem}

\noindent Here and throughout, $\widetilde{O}(\cdot)$ suppresses
logarithmic factors in its argument.

In fact, we prove the stronger statement that it suffices for $X$ to match
the moments of $G$ up to total degree $M$, i.e., that
$\E[r(X)]=\E[r(G)]$ for every polynomial $r$ of degree at most $M$
(see Theorem~\ref{thm:main}). This condition holds for
$M$-wise independent standard Gaussians, as each monomial of degree
at most $M$ depends on at most $M$ coordinates. The converse is false
even for $n=1$, as the first $M$ moments of a standard Gaussian can
be matched by a discrete distribution. 

By the duality between moment matching and sandwiching
polynomials~\cite{Baz09,KM13}, we can equivalently state
Theorem~\ref{thm:main} as follows. For every degree-$k$ PTF $f$, there
exist polynomials $p_\ell,p_u$ of degree $\widetilde{O}(k^2/\eps^2)$
such that
$ p_\ell(x) \leq f(x) \leq p_u(x)$ for all  $x\in\R^n$
and $\E[p_u(G)-p_\ell(G)] \leq \eps$.

As was previously observed in~\cite{OD12,Kan14prg},
$\Omega(k^2/\eps^2)$-wise independence is necessary in general,
for sufficiently small $\eps$.
An explicit proof of this lower bound follows from
the construction in~\cite[Lemma~41 and proof of Proposition~21]{DiakonikolasKPZ21}.

\vspace{-0.3cm}

\paragraph{Relation to Pseudorandom Generators.}
One motivation for studying bounded independence is to obtain explicit
pseudorandom generators (PRGs). For example, combining~\cite{DGJSV10}
with standard constructions of $M$-wise independent bits gives a PRG for
halfspaces over the hypercube with seed length
$\widetilde{O}(1/\eps^2)\log n$.
A line of work led to PRGs with nearly optimal seed length
for halfspaces over the hypercube~\cite{MZ13,GOWZ10,GKM18} and under
the Gaussian distribution~\cite{GOWZ10,Kan14prg,KM15,GKM18}.\footnote{See
also~\cite{MZ13,KRS12,KM15} for spherical caps,~\cite{GMRZ13,GKM14,De15}
for restricted classes of halfspaces and combinatorial sums,
and~\cite{GOWZ10,HKM12,CDS19,OST22} for intersections and other
functions of halfspaces.}

For degree-$k$ PTFs over the hypercube, \cite{MZ13}
gave a PRG with seed length $(k/\eps)^{O(k)}\log n$.
The second author~\cite{Kan17} obtained a seed length of
$C_k (1/\eps)^{O(1)}\log n$, where $C_k$ depends only on $k$.
For $k=2$, \cite{KR18} obtained a subpolynomial dependence
on $1/\eps$. See also~\cite{KL18,KKLMO20,Kum25} for PRGs for PTFs
and related circuit classes in the small error regime.

In the Gaussian setting, a sequence of works by the second
author~\cite{Kan11prg,Kan17,Kan14prg,Kan15} gave PRGs with
subpolynomial dependence on $1/\eps$ for any fixed $k$ and
polylogarithmic dependence for $k=2$. The dependence on $k$ in
the general case was at least exponential. 
\cite{OST20} obtained a quasipolynomial dependence on $k$.
Subsequently, \cite{OSTK21} and, independently, \cite{KM22} gave PRGs 
with seed length $\poly(k/\eps)\log n$.
We emphasize that the analyses of~\cite{OSTK21,KM22} crucially
rely on full independence across blocks, which bounded
independence alone does not guarantee.

\vspace{-0.3cm}

\paragraph{Applications to Learning Theory.}
Low-degree sandwiching polynomials have recently found a number of
applications in learning theory, including testable
learning~\cite{GKK23,STW24,DIKL26}, learning with distribution
shift~\cite{CKKSV24,CGKSV26}, and approximate agnostic learning
of multi-index models~\cite{DKM26,DIKM26}.
See also~\cite{KSV26} for an overview.
In particular, combining our sandwiching degree bound
with~\cite{GKK23} immediately gives a testable agnostic learner
for degree-$k$ PTFs under the standard Gaussian distribution
with time and sample complexity $n^{\widetilde{O}(k^2/\eps^2)}$.
This improves on the $(n/\eps)^{O_k(\eps^{-4k\cdot 7^k})}$
bound of~\cite{STW24} and matches, up to logarithmic factors
in the exponent, the Statistical Query lower bound of~\cite{DiakonikolasKPZ21}
for standard agnostic learning.
The same complexity bound follows for testable learning with
distribution shift under Gaussian training marginals
by combining our result with~\cite{CKKSV24}.

Finally, we note that the question of fooling Gaussian PTFs via moment matching
also arises naturally in the study of lower bounds against
PTF tests for Non-Gaussian Component Analysis
(NGCA)~\cite{DKLP25}.

\vspace{-0.3cm}

\subsection{Proof Overview} 
Our proof combines strong anticoncentration with a smoothing technique
based on the Ornstein--Uhlenbeck wave operator. 
The wave operator is a new ingredient in the study of PTFs,
and we expect it to find applications beyond the problem
of bounded independence.

Let $f(x)=\mathbf{1}\{p(x)>0\}$, where $p$ is a nonconstant polynomial
of degree at most $k$, and suppose that $X$ matches the moments of $G$
up to total degree $M$. 
We start by partitioning $\R^n$ into three sets $E^+$, $E^-$, and $F$.
For $C$ a sufficiently large constant multiple of $k/\eps$, let $E^+$
be the set of points $x$ with $p(x)>0$ satisfying
$\|\nabla^j p(x)\|_2\leq C^j |p(x)|$ for all $j\geq 1$. 
Here $\nabla^j p(x)$ is the tensor of $j$-th partial derivatives
of $p$ at $x$, indexed by ordered $j$-tuples of coordinates,
and $\|\cdot\|_2$ denotes the Euclidean norm of its entries.
We define $E^-$ analogously for $p(x)<0$ and let $F$ be the complement
of $E^+\cup E^-$.
By strong anticoncentration (Lemma~\ref{lem:ac}), $\pr(G\in F)\leq\eps/2$.
Moreover, by Taylor's theorem (Lemma~\ref{lem:taylor}), for some
$\rho=\Theta(\eps/k)$, $p$ is positive within Euclidean distance
$\rho$ of $E^+$ and negative within distance $\rho$ of $E^-$.

We would like to replace the indicators of these three sets by
low-degree polynomials that sum to one and are essentially supported
on the corresponding sets. By essentially supported on $S$, we mean that very little of the
Gaussian $L^2$ mass of the polynomial lies at Euclidean distance
more than $\rho$ from $S$.
The issue with using Gaussian smoothing here is the dependence
on the dimension. Indeed, adding independent $N(0,\rho^2)$ noise
to each coordinate typically moves a point by $\Theta(\rho\sqrt{n})$
in Euclidean distance, while we can only afford to move it by $\rho$.

For this, we make use of the Gaussian wave operators $V_u$.  
The important property of $V_u$ is \emph{finite speed
of propagation}~\cite{vNP16}. Namely, $V_u\mathbf{1}_S$ is supported
on points at distance at most $|u|$ from $S$, independent of $n$
(Lemma~\ref{lem:wave}).
To obtain a polynomial, we average $V_u$ over a suitably chosen
random time $U$. Indeed, $V_u$ acts on the degree-$m$ Hermite
component of a function by multiplying it by $\cos(u\sqrt{m})$.
Thus, if the characteristic function of $U$, i.e., the Fourier
transform of its distribution, is supported on $[-B,B]$, we have
$\E[\cos(U\sqrt{m})]=0$ for $m>B^2$. 
Consequently, for any measurable set $S$,
$w_S=\E[V_U\mathbf{1}_S]$ is a polynomial of degree at most $B^2$
(Corollary~\ref{cor:wave-poly}).
Moreover, since $V_u$ is an $L^2$ contraction and only times
$|u|>\rho$ contribute at distance more than $\rho$ from $S$,
the $L^2$ norm of $w_S$ restricted to such points is at most
$\pr(|U|>\rho)\|\mathbf{1}_S\|_2$.

Writing $w_E^\pm=w_{E^\pm}$, we have $w_E^++w_E^-+w_F=1$
by linearity and the fact that $V_u(1)=1$.
To take advantage of the above $L^2$ bound, we write
$f=f \cdot (w_E^++w_E^-+w_F)^2$ and expand the square.
The main challenge is to show that $\E[f(X)(w_E^-(X))^2]$
is small (Proposition~\ref{prop:negative}).
Since $f$ vanishes within distance $\rho$ of $E^-$, the above
$L^2$ bound immediately gives
$\E[f(G)(w_E^-(G))^2]\leq\pr(|U|>\rho)^2$.
The difficulty is that $f \cdot (w_E^-)^2$ need not be a polynomial,
so we cannot directly appeal to moment matching.

To circumvent this difficulty, we further partition $E^-$ according
to the dyadic interval containing $|p(x)|$, allowing us to use a
different polynomial upper bound on $f$ for each piece.
Consider one such piece $S$, on which $-2a<p(x)\leq -a$,
for some $a>0$. We use the simple observation that for any
positive integer $t$, 
\vspace{-0.1cm}
\[
    f(x)w_S(x)^2 \leq w_S(x)^2
    \big(1+p(x)/(2a)\big)^{2t}
    \qquad \text{for all } x\in\R^n \;.
\]
The right-hand side is a polynomial of degree at most $2B^2+2kt$.
Thus, for $M>2B^2+2kt$, it suffices to bound its expectation
under $G$.

On $S$, the factor multiplying $w_S(x)^2$ is at most $4^{-t}$.
The issue is that this factor can grow rapidly as we move away
from $S$. Here we use strong anticoncentration a second time.
Since $\|\nabla^j p(x)\|_2\leq C^j |p(x)|\leq 2aC^j$ on $S$,
Taylor's theorem allows us to bound the growth of $p/(2a)$
as a function of the distance from $S$, independently of $a$. 
By finite speed of propagation, this distance is at most $|u|$ on the support of $V_u\mathbf{1}_S$. 
Thus, we can reduce the problem to bounding the moments of $U$ of order at most $2kt$ (Lemma~\ref{lem:band}).

We combine the bounds for $O(k\log(k/\eps))$ suitably chosen
pieces of $E^-$ using Cauchy--Schwarz and bound the contribution
of the remaining set, which has small Gaussian measure, via
moment matching (Proposition~\ref{prop:negative}). 
We show that for $t=\Theta(\log(k/\eps))$ the required moment bounds
can be achieved with $B=\widetilde{O}(k/\eps)$
(Corollary~\ref{cor:U}), giving the desired degree bound.

\section{Proof of Theorem~\ref{thm:main-inf}}

Our proof hinges on two main ingredients: a smoothing method based on the Gaussian wave operator, 
and strong anticoncentration.

\vspace{-0.3cm}

\new{\paragraph{Smoothing via the Ornstein--Uhlenbeck Wave Operator.}
We use $G$ to denote both the standard Gaussian distribution
$N(0,I_n)$ and a random vector with this distribution.
Unless otherwise specified, for functions on $\R^n$ we write
$\|f\|_q=(\E[|f(G)|^q])^{1/q}$ for $q=1,2$. 
Our smoothing procedure is inspired by a classical technique
in harmonic analysis that exploits the finite propagation
speed of solutions to the wave equation to construct
spatially localized smoothing operators
(see, e.g., \cite{CGT82}).
We use this technique in Gaussian space, where the resulting
smoothing operators have the additional useful property that
they can be chosen to output low-degree polynomials.

To motivate the definition, recall that the
Ornstein--Uhlenbeck operator
$
    L = -\Delta + x \cdot \nabla
$
acts on Hermite polynomials of degree $m$ by multiplication
by $m$. Consider the associated wave equation
\[
    \frac{\partial^2 u}{\partial t^2} = -Lu,
    \qquad u(0,x)=f(x), \qquad
    \frac{\partial u}{\partial t}(0,x)=0.
\]
Writing $f^{(m)}$ for the degree-$m$ Hermite component of $f$,
we see that the degree-$m$ component of the solution at time
$t$ is simply $\cos(t\sqrt{m})f^{(m)}$.
This motivates the following definition.}

\begin{definition}[Ornstein--Uhlenbeck Wave Operator]
For $t \in \R$, define the operator $V_t : L^2(G) \to L^2(G)$ 
by $V_t f = \sum_{m=0}^\infty \cos(t \sqrt{m}) f^{(m)}$.
\end{definition}

We note three important features of this operator:

\begin{lemma}[Finite Speed of Propagation and $L^2$ Contraction]\label{lem:wave}
For $f \in L^2(G)$ and $t \in \R$, we have that:
\begin{itemize}
\item[(a)] $\|V_t f\|_2\leq\|f\|_2$.

\item[(b)] $V_t f$ is supported on points within $|t|$ 
of the support of $f$ in Euclidean distance. Namely, 
if $\mathrm{supp}(f) = S$ and 
$S_t = \{x \in \R^n: \textrm{ there exists } y \in S: 
|x-y| \leq |t|\}$, then $V_t f$ is supported on $S_t$.
\item[(c)] $V_t$ is a linear operator that fixes constant functions.
\end{itemize}
\end{lemma}

\begin{proof}
Parts (a) and (c) follow from orthogonality and the degree-zero term.
Part (b) follows from the finite speed of propagation for the
Ornstein--Uhlenbeck wave equation established by \cite{vNP16} (Theorem~5.4). 
Indeed, take $E=H=\R^n$, $i_H=I_n$ and $S(s)=e^{-s/2}I_n$ in their notation. Then
$D=\left(\begin{smallmatrix}0&\nabla^*\\ \nabla&0\end{smallmatrix}\right)$
with propagation speed at most one for $e^{itD}$.
Here $\nabla^*$ denotes the adjoint of the gradient with respect
to Gaussian measure. 
The first component of $e^{itD}(f,0)$ is
$\cos(t\sqrt{\nabla^*\nabla})f=V_t f$, since
$\nabla^*\nabla=-\Delta+x\cdot\nabla$ acts by $m$ on the degree-$m$ Hermite part.
\end{proof}

We can think of an average of the $V_t$ as a smoothing operator.
Of particular interest to us is Lemma~\ref{lem:wave}(b) 
which implies that $V_t$ does not enlarge the support of the function 
by very much for small $|t|$.
So if $V_t$ is applied for example to $\mathbf{1} \{ p(x) > 0 \}$, 
the resulting function will not encroach much into the realm 
of negative values of $p$. However, 
matching moments fixes the expectation 
of every polynomial up to the corresponding degree, so we will want a form
of this smoothing operator that actually outputs polynomials. 
Thus, we define:

\begin{definition}[Averaged Wave Operator]\label{def:average}
For a real-valued random variable $U$ and $f\in L^2(G)$, define
$W_U f=\E[V_U f] =\sum_{m=0}^\infty \E[\cos(U\sqrt{m})] f^{(m)}$, 
where the expectation of $V_U f$ is taken in $L^2(G)$.
We write $u\sim U$ for a draw from the distribution of $U$.
\end{definition}

Of particular interest is the following corollary. 
\begin{corollary}[Low-Degree Polynomial Smoothing]\label{cor:wave-poly}
If the Fourier \new{transform $\phi_U(\xi)=\E[e^{i\xi U}]$} of $U$ is supported on $[-B,B]$, 
then for any $f \in L^2(G)$, we have that $W_U f$ is a polynomial of degree at most $B^2$.
\end{corollary}

\new{Indeed, if $m>B^2$, then $\sqrt{m}>B$ and hence
$\E[e^{iU\sqrt{m}}]=0$ by our assumption on the Fourier transform
of $U$. Taking real parts gives $\E[\cos(U\sqrt{m})]=0$,
so the degree-$m$ Hermite component of $W_U f$ vanishes.}

\new{Since two polynomials that agree almost everywhere under $G$
are identical, we can identify $W_U f$ with a
polynomial on $\R^n$. In particular, we can evaluate this polynomial
under distributions that are not absolutely continuous with
respect to $G$.}

Thus, if we construct a probability distribution $U$ 
with bounded Fourier support and sharp tail bounds, 
then $W_U f$ will be a smoothed version of $f$ that is a 
low-degree polynomial and which assigns very little $L^2$ mass 
to points far from the support of $f$. 
\new{Indeed, outside $S_r$ ($S=\mathrm{supp}(f)$, $r\geq 0$)
its $L^2$ norm is at most} 
\new{$\pr(|U|>r)\|f\|_2$ by Lemma~\ref{lem:wave} and the triangle inequality.}

\vspace{-0.3cm}

\paragraph{Strong Anticoncentration.}
While the previous tool lets us produce smoothed indicators that 
do not assign too much mass \new{far outside the original set},
we also need to know that the probability
of lying close to \new{the decision} boundary is not too big. 
For this, we use a tool called \emph{strong anticoncentration}.

\begin{definition}[Strong Anticoncentration at a Point] \label{def:strong-ac}
We say that a \new{smooth} function $f$ satisfies strong anticoncentration 
with parameter $C\new{>0}$ at a point $x$ if
\new{$\|\nabla^t f(x)\|_2 \leq C^t |f(x)|$}
for all \new{positive integers} $t$. \new{Here $\|\cdot\|_2$ is the Euclidean norm}
\new{of the tensor of all ordered partial derivatives.}
\end{definition}

\new{The following lemma is a sharpening of~\cite[Lemma~3.2]{DKLT26},
removing the logarithmic factors in the derivative bound.
Our proof builds on and simplifies the argument
of~\cite[Section~3.1.2]{DKLT26}, which in turn builds on
earlier work on strong anticoncentration~\cite{Kan11prg,Kan14gl,KM22}.}

\begin{lemma}[Simultaneous Derivative Bounds for Polynomials of Gaussians]\label{lem:ac}
If $k\geq 1$, $C>0$, and $p$ is a polynomial of degree at most $k$,
then for $x\sim G$ we have that $p$ satisfies strong 
anti-concentration with parameter $C$ at point $x$ with probability 
at least $1-\new{O(k/C)}$.
\end{lemma}
\redstart%
\begin{proof}
We first bound the gradient of a scalar polynomial relative to its
value. We then extend this bound to vector-valued polynomials and
apply it to a single vector containing all derivatives of $p$.

Let $q$ be a polynomial of degree at most $k$ and let $L>0$.
We claim that $\pr(\|\nabla q(G)\|_2>L|q(G)|)=O(k/L)$. 
Indeed, for a nonzero real trigonometric polynomial $P$ of degree at most $k$
and uniform $\theta$ on the circle, $\pr(|P'(\theta)|>L|P(\theta)|)=O(k/L)$.
To see this, factor $z^k P(\theta)$, $z=e^{i\theta}$, and reflect roots across
the unit circle to write $|P(\theta)|=c\prod_{j=1}^d|1-a_j z|$,
where $|a_j|\leq 1$ and $d\leq 2k$.
The function $J(z)=\sum_{j=1}^d(1+a_jz)/(1-a_jz)$ has nonnegative
real part in the open unit disk. Logarithmic differentiation gives
$\Im J(e^{i\theta})=2P'(\theta)/P(\theta)$ away from the zeros of $P$.
The real part of $J/(L+J)$ lies in $[0,1]$ and is at least $1/2$
when $|J|\geq L$. By the mean value property and bounded convergence,
the average of this real part over the unit circle is
$J(0)/(L+J(0))=d/(L+d)$. Thus,
$
    \pr_\theta(|P'(\theta)|>L|P(\theta)|)
    \leq \pr_\theta(|J(e^{i\theta})|\geq L)
    \leq \frac{2d}{L+d}=O(k/L) \;.
$
We apply this estimate to $P(\theta)=q(X\cos\theta+Y\sin\theta)$
for independent $X,Y\sim G$. The case $P\equiv 0$ is immediate.
At each $\theta$ the position and velocity are independent standard Gaussians,
so given position $x$, $P'(\theta)$ has law $\|\nabla q(x)\|_2 Z$ for
$Z\sim N(0,1)$. Since $\pr(|Z|\geq 1)$ is constant, the gradient bound follows.

We extend the gradient bound to a vector $Q$ of such polynomials
using the projection argument of \cite{KM22} (proof of Lemma~20).
We apply the scalar bound to the polynomial $\langle Q(x),y\rangle$
of degree at most $k+1$ in $(x,y)$, where $y$ is an independent
standard Gaussian vector. We fix $x$ and let $A=DQ(x)$ be the Jacobian
of $Q$ at $x$. With probability at least $1/8$ over $y$, we have 
$\|A^\top y\|_2\geq \|A\|_F/2$ and $|\langle Q(x),y\rangle|\leq 4\|Q(x)\|_2$.
Indeed, the first event has probability at least $3/16$ by Paley--Zygmund
since $\E\|A^\top y\|_2^2=\|A\|_F^2$ and $\E\|A^\top y\|_2^4\leq 3\|A\|_F^4$, 
and the second fails with probability
at most $1/16$. On the intersection of these two events, if
$\|A\|_F>L\|Q(x)\|_2$, then
$
    \|\nabla_{x,y}\langle Q(x),y\rangle\|_2
    \geq \|A^\top y\|_2
    > (L/8)|\langle Q(x),y\rangle| . 
$
Averaging over $x\sim G$ and applying the scalar bound
with parameter $L/8$ gives
$\pr(\|DQ(G)\|_F>L\|Q(G)\|_2)=O(k/L)$.

To control all derivative orders simultaneously, 
take $Q=(p,C^{-1}\nabla p,\ldots,C^{-k}\nabla^k p)$.
Then $\|DQ\|_F^2=C^2(\|Q\|_2^2-p^2)$, and failure of
Definition~\ref{def:strong-ac} implies $\|Q\|_2^2>2p^2$.
The result follows by taking $L=C/\sqrt{2}$.
\end{proof}
\redstop%

\new{For polynomials, Taylor's theorem gives the following bound on
relative change at a point of strong anticoncentration.}

\begin{lemma}[Relative Change under Euclidean Perturbations]\label{lem:taylor}
Let $p$ be a degree at most $k$ polynomial that satisfies strong anti-concentration with 
parameter $C$ at $x$. Then for $y \in \R^n$,
$|p(x+y)-p(x)| \leq |p(x)| \max_{1 \leq m \leq k}( (\new{2e}C|y|/m)^m)$.
\end{lemma}
\begin{proof}
This follows from Taylor expansion. 
Namely:
\begin{align*}
|p(x+y)-p(x)| &= \Big| \sum_{m=1}^k y^{\otimes m} \cdot \nabla^m p(x)/m! \Big| 
\leq \sum_{m=1}^k |y|^m \| \nabla^m p(x) \|_2 / m!\\ 
&\leq  \sum_{m=1}^k  2^{-m}(\new{2e}|y|/m)^m \|\nabla^m p(x)\|_2 
\leq    |p(x)|   \max_{1 \leq m \leq k} (\new{2e}C|y|/m)^m.
\end{align*}
\new{Here we used $m!\geq (m/e)^m$ and $\sum_{m=1}^k 2^{-m}\leq 1$.}
\end{proof}

Notice in particular that if $|y| \new{< 1/(2eC)}$ \new{then} $p(x+y)$ 
will have the same sign as $p(x)$.

\vspace{-0.3cm}

\paragraph{Setup and Notation.} 
Let $k\geq 1$ be an integer and $p$ a polynomial of degree at most $k$ on $\R^n$ 
and let $f(x) = \mathbf{1}\{ p(x) > 0 \}$ 
be the corresponding threshold function. 
We may assume $p$ is nonconstant, as otherwise the result is immediate. 
Let $\mu$ be an arbitrary probability measure on $\R^n$ 
that matches moments through total degree $M$ with $G$, i.e., 
every polynomial of degree at most $M$ has the same finite expectation 
under the two measures, for $M$ roughly $\widetilde{O}((k/\eps)^2)$.
We write $\E[f(\mu)]$ for $\E_{x\sim\mu}[f(x)]$, and similarly for $G$. 
We wish to show that $|\E[f(G)] - \E[f(\mu)]| < \eps$
for all sufficiently small $\eps>0$.
Fix $0<\delta<1$ and take $C$ to be a sufficiently large constant
multiple of $k/\delta$. We will eventually take $\delta=\eps/2$.
Let $E^+$ consist of the points $x$ with $p(x)>0$ at which $p$
satisfies strong anticoncentration with parameter $C$. Define $E^-$
analogously for $p(x)<0$, and let $F=\R^n\setminus(E^+\cup E^-)$.
By Lemma~\ref{lem:ac}, $F$ has Gaussian mass at most $\delta$, 
since $p(G)\neq 0$ almost surely. By Lemma~\ref{lem:taylor}, both $E^+$ and $E^-$ are
at Euclidean distance $\Omega(1/C)$ from the zero set of $p$.

Finally, we will find a random variable $U$ whose Fourier transform 
is supported on $[-B,B]$ (for $B <\sqrt{M/2}$) 
with good bounds on its higher moments. As we will see,
$\E[|U|^t]\new{\leq (O(t\log^2(2t))/B)^t}$ for positive integers $t$. 
Then we define the operator $W_U$, and let 
$W_U \new{\mathbf{1}_{E^+}} = w_E^+$, $W_U \new{\mathbf{1}_{E^-}} = w_E^-$, 
and $W_U \mathbf{1}_F = w_F$. 
Note that $w_E^+ + w_E^- + w_F = W_U (\new{\mathbf{1}_{E^+}} + \new{\mathbf{1}_{E^-}} + \new{\mathbf{1}_F}) = W_U (1) = 1$ \new{pointwise}. 
Also note that each of $w_E^+$, $w_E^-$, $w_F$ 
is a polynomial of degree at most $B^2$.

We now want to show that $\mu$ fools the expectation of 
$f = f \cdot ( w_E^+ + w_E^- + w_F)^2$. Expanding this out to six terms, 
we show that $\mu$ fools each individually. 
Perhaps the most instructive is the expectation of $f \cdot (w_E^-)^2$. 
This should have small expectation over the Gaussian
because almost all of the $L^2$ mass of $w_E^-$ comes from points 
close to $E^-$ in Euclidean distance, but those points all have $p(x) < 0$. 
By \new{splitting $E^-$ according to $|p|$ and using a separate upper bound on} $f$ by a 
polynomial in $p$ \new{for each piece}, 
we can also show that this will have small expectation over $\mu$. 
For $f \cdot (w_E^+)^2$, we note that $(w_E^+)^2$ has the same expectation 
under $G$ and $\mu$, so it suffices to consider the difference 
in expectations for $(1-f) \cdot (w_E^+)^2$, which is analogous to the previous case. 
We bound the expectation of $f w_F^2$ by noting that $\mathbf{1}_F$ 
(and thus $w_F$) has small $L^2$ norm. Finally, the cross terms will also have small expectation differences by Cauchy--Schwarz.

Thus, our entire argument hinges on showing that the expectation over $\mu$
of $f \cdot (w_E^-)^2$ \new{is small. 
For a positive integer $t$, assume $\E[|U|^{2kt}]<\infty$ and write}
\[
 \new{R_t=\max_{1\leq m\leq k}\E\Big[\Big(\frac{12eC|U|}{m}\Big)^{2mt}\Big].}
\]
\noindent We prove the next proposition for both $f=\mathbf{1}\{p>0\}$
and $f=\mathbf{1}\{p\geq 0\}$. We will need the latter case
when we apply the proposition to $1-f=\mathbf{1}\{-p\geq 0\}$,
since $\mu$ may assign positive mass to the zero set of $p$.

\begin{proposition}[Bounding the Contribution of $E^-$]\label{prop:negative}
If $M > 2B^2 + 2kt$,  then
\[
\E_{x \sim \mu}[f(x) (w_E^-(x))^2] \leq \new{\eps^3} +
O(k \log(k/\eps))\new{\big((3/4)^{2t}+R_t\big)}.
\]
\end{proposition}
\begin{proof}
We will first need to split $E^-$ up into regions on which $|p|$ 
is roughly constant. Thus, for integers $s$, we let $E^s$ 
be the set of points in $E^-$ with $|p(x)|$ in $[2^s,2^{s+1}\new{)}$. 
Letting $w_E^s = W_U \mathbf{1}_{E^s}$, 
we show the following:

\begin{lemma}[A Single Dyadic Band]\label{lem:band}
If $M > 2B^2 + 2kt$,  
then  
$\E_{x \sim \mu}[f(x)(w_E^s(x))^2] \leq  |E^s|\new{\big((3/4)^{2t}+R_t\big)}$,
where $|E^s|$ is the Gaussian measure of $E^s$.
\end{lemma}
\begin{proof}[Proof of Lemma~\ref{lem:band}]
For this we consider the expectation of 
$Q(x) = (w_E^s(x))^2(1+p(x) 2^{-s-1})^{2t}$. 
Note that $Q(x)$ is a polynomial of degree at most $M$ 
that is pointwise at least as big as $f \cdot (w_E^s)^2$\new{, even when $p(x)=0$}. 
Thus, by moment matching, it suffices to bound the expectation of $Q(G)$. 
On the other hand, \new{for independent $u,u'\sim U$,} we have that
\[
\E_{x \sim G}[Q(x)]
= \E_{u,u' \sim U}\left[\E_{x \sim G}\left[(V_u\new{\mathbf{1}_{E^s}})(x)
(\new{V_{u'}}\new{\mathbf{1}_{E^s}})(x)
(1+p(x) 2^{-s-1})^{2t}\right]\right].
\]
\new{For a bounded multiplier this follows by bilinearity in $L^2(G)$.}
\new{For the multiplier above, first truncate it at height $N$, then let $N$ tend to infinity}
\new{using monotone convergence on the left and the integrable absolute bound below on the right.}
\new{By Lemma~\ref{lem:wave},} $V_u\new{\mathbf{1}_{E^s}}$ is supported on points within Euclidean distance 
$\new{|u|}$ of $\new{\overline{E^s}}$ and similarly for $V_{u'}$. 
Thus, $v_{u,u'}\new{(x)} := (V_u \new{\mathbf{1}_{E^s}})(x) (\new{V_{u'}} \new{\mathbf{1}_{E^s}})(x)$ 
is supported on points within distance $\min(\new{|u|,|u'|})$ of $\new{\overline{E^s}}$. 
Furthermore, since $V_u$ and $V_{u'}$ do not increase $L^2$ norm, 
$\new{\|v_{u,u'}\|_1} \leq |E^s|$.
On the other hand, by Lemma~\new{\ref{lem:taylor} and continuity}, 
for points within Euclidean distance $|u|$ of a point in $\new{\overline{E^s}}$, 
we have that $p(x)$ is within $\new{2^{s+1} T(u)}$ of some point in
\new{$[-2^{s+1},-2^s]$, where $T(u)=\max_{1\leq m\leq k}(2eC|u|/m)^m$.}
For such points, \new{$|1+p(x)2^{-s-1}|\leq 1/2+T(u)$,}
\new{which is at most $3/4$ if $T(u)\leq 1/4$, and otherwise at most $3T(u)$.}
Thus, in any case
\[
 (1+p(x)2^{-s-1})^{2t} \leq \new{(3/4)^{2t}}
 + \max_{1 \leq m \leq k}(\new{6e}C|u|/m)^{2mt}.
\]
Therefore, we have that
\begin{align*}
\E_{x \sim G}[Q(x)]
&= \E_{u,u' \sim U}\left[\E_{x \sim G}\left[
v_{u,u'}(x)(1+p(x)2^{-s-1})^{2t}\right]\right]\\
&\leq |E^s|\Big((3/4)^{2t}+
\E_{u\sim U}\big[\max_{1\leq m\leq k}(6e C|u|/m)^{2mt}\big]\Big)\\
&\leq |E^s|\Big((3/4)^{2t}+
\sum_{m=1}^k 2^{-2mt} R_t\Big) \leq |E^s|\big((3/4)^{2t}+R_t\big).
\end{align*}
This completes the proof of Lemma~\ref{lem:band}.
\end{proof}

To go from the proof of Lemma~\ref{lem:band} to that of Proposition~\ref{prop:negative}, 
we note that by standard concentration and anticoncentration results, 
there is a set $S$ of $O(k \log(k/\eps))$ many values of $s$ 
so that except with probability $(\eps/k)^4$ a random $x \sim G$ 
has $|p(x)|$ in $[2^s,2^{s+1}\new{)}$ for some $s \in S$. 
\redstart%
Indeed, letting $a=\E[|p(G)|]$ and $\eta=(\eps/k)^4$, the
Carbery--Wright inequality~\cite[Theorem~8 with $q=k$]{CW01}
and Markov's inequality give
\[
 a\left(\frac{\eta}{2A k}\right)^k \leq |p(x)| \leq \frac{2a}{\eta}
\]
except with probability at most $\eta$, for an absolute constant $A$.
Take all dyadic intervals meeting this range.
\redstop%

Writing $\mathbf{1}_{E^-} = \sum_{s \in S} \mathbf{1}_{E^s} + \mathbf{1}_{H}$ for some set $H$ of 
Gaussian mass at most $\new{\eta}$, we find that 
$w_E^- = \sum_{s \in S} w_E^s + w_H$, 
where $w_H = W_U \mathbf{1}_H$\new{. By moment matching and contraction,}
\[
\new{\E_{x\sim\mu}[w_H(x)^2]=\E_{x\sim G}[w_H(x)^2]\leq\eta.}
\]
We have that
\begin{align*}
\E_{x \sim \mu}[ f(x) (w_E^-(x))^2 ]
&= \E_{x \sim \mu} [ ( f(x)w_H(x) + \sum_{s \in S} f(x) w_E^s(x) )^2] \\
&\leq (|S|+1)\Big( \new{\E_{x\sim\mu}}[f(x) w_H(x)^2] +
\sum_{s\in S}\E_{x \sim \mu}[ f(x) (\new{w_E^s}(x))^2]\Big)\\
&\leq \new{(|S|+1)}\Big(\new{\eta} + \new{\sum_{s\in S}} |E^s|\new{\big((3/4)^{2t}+R_t\big)}\Big)\\
&\leq O(k \log(k/\eps))\left((\eps/k)^4+\new{(3/4)^{2t}+R_t}\right).
\end{align*}
\new{Since $k\log(k/\eps)(\eps/k)^4=o(\eps^3)$ uniformly in $k\geq 1$,}
\new{this proves Proposition~\ref{prop:negative}.}
\let\oldqedsymbol\qedsymbol\renewcommand{\qedsymbol}{\new{\oldqedsymbol}}%
\end{proof}

Returning to $f(x)=\mathbf{1}\{p(x)>0\}$, we get our main result:

\begin{proposition}[Fooling Error in Terms of the Moments of $U$] \label{prop:main}
With the notation as above \new{and $M>2B^2+2kt$,} we have that
\begin{displaymath}
|\E[f(G)] - \E[f(\mu)]| \leq \delta + O(\eps^{3/2}) +
O\left(\sqrt{k \log(k/\eps)}\right)\new{\big((3/4)^t+\sqrt{R_t}\big)}.
\end{displaymath}
\end{proposition}

\begin{proof}
Using the strategy above we note that for any distribution $H$ that matches $M$ 
moments with the standard Gaussian,
\begin{align*}
\E[f(H)] = \E_{x \sim H}\big[ f(x)\big(& (w_E^+(x))^2 + (w_E^-(x))^2 + (w_F(x))^2 \\
 &+ 2 \new{w_E^+(x) w_E^-(x)} + 2 \new{w_E^+(x) w_F(x)} + 2 \new{w_E^-(x) w_F(x)}\new{\big)\big]}.
\end{align*}
For each of these $6$ terms, we will show that any such distribution $H$
fixes the expectation of the appropriate term to small error. 
For this, we will either show that the expectation is forced to be small 
for any such $H$ or that replacing $f$ by $1-f = \mathbf{1}\{p \leq 0\}$ 
forces it to be small\new{. Indeed, for any product $q$ of two of the weights,}
\new{$\E_{x\sim H}[f(x)q(x)]+\E_{x\sim H}[(1-f(x))q(x)]=\E_{x\sim G}[q(x)]$}
\new{by moment matching, since $\deg q\leq 2B^2$.}

\new{All expectations below are over $x\sim H$. For each of the three weights,}
\new{moment matching fixes its second moment, which is at most one by contraction.}
\new{Let $D$ be the minimum of one and the bound in Proposition~\ref{prop:negative}.}
The \new{bound $D$ on the} expectation of $f(x) (w_E^-(x))^2$ follows immediately from Proposition~\ref{prop:negative}.
The \new{same bound on the} expectation of  $(1-f(x))(w_E^+(x))^2$ 
follows from applying Proposition~\ref{prop:negative} after replacing the polynomial 
$p$ by $-p$ \new{and using the non-strict version, since $1-f(x)=\mathbf{1}\{-p(x)\geq 0\}$}.
The expectation of $f(x) (w_F(x))^2$ is at most the expectation of $w_F^2$, 
which is $\E[w_F(G)^2] \leq \E[\mathbf{1}_F(G)] \leq \delta$.
The absolute value of the expectation of $f(x) (w_E^+(x)) (w_E^-(x))$ is at most 
$\sqrt{\E[ f(x)(w_E^-(x))^2]\E[w_E^+(x)^2]}$ by Cauchy--Schwarz. 
The first expectation can be bounded by Proposition~\ref{prop:negative} 
and the second by $\E[\mathbf{1}_{E^+}(G)] \leq 1$.
The absolute value of the expectation of  $f(x) (w_E^-(x))(w_F(x))$ is then bounded similarly, 
as is that of $(1-f(x)) (w_E^+(x))(w_F(x))$.

\new{The three diagonal expectations (using $1-f$ for the positive piece)}
\new{lie in $[0,D]$, $[0,D]$, and $[0,\delta]$, respectively.}
\new{For each cross term (using $1-f$ for $w_E^+w_F$), the expectation}
\new{before its factor of two is bounded in absolute value by $\sqrt D$.}
\new{Thus $|\E[f(G)]-\E[f(\mu)]|\leq \delta+2D+12\sqrt D$.}
This completes the proof of Proposition~\ref{prop:main}.
\end{proof}

\vspace{-0.4cm}

\paragraph{Choice of the Random Time and Parameters.} 
Proposition~\ref{prop:main} essentially proves our final result, 
except for finding appropriate settings of the relevant parameters. 
All of these are relatively straightforward except for the choice of $U$, 
which must have bounded Fourier support along with tight bounds on its higher moments. 
For this we need the following lemma.

\begin{lemma}[Controlled Moments under a Fourier Support Constraint]\label{lem:time}
There exists a probability distribution $X$ on $\R$ with its Fourier transform 
supported in $[-2,2]$ and for all positive integers $t$:
$\E[X^{2t}] \new{\leq (A t\log^2(2t))^{2t}}$ \new{for an absolute constant $A$}.
\end{lemma}
\begin{proof}
Consider the function $h$ supported in $[-1,1]$ 
with $h(t) = \exp(-e^{1/(1-t^2)})$ for $|t|<1$ and $0$ otherwise. 
We let the density of $X$ be the square of the inverse Fourier transform of $h$
times a normalization constant. This is nonnegative since $h$ is real and even, 
and integrable since $h$ is in $L^2$.
Furthermore, the Fourier transform of the distribution of $X$ is
\new{$(h\ast h)/(h\ast h)(0)$}, which is supported on $[-2,2]$.
It remains to bound the moments of $X$.

Letting $g$ be the density of $X$, we have that
$
\E[X^{2t}] = \int g(x)x^{2t}\,dx
\new{= (-1)^t\frac{(h\ast h)^{(2t)}(0)}{(h\ast h)(0)}}
\new{= \frac{\|h^{(t)}\|_2^2}{\|h\|_2^2}.}
$
\new{Here we used $(h\ast h)^{(2t)}=h^{(t)}\ast h^{(t)}$ and the evenness of $h$,}
\new{with norms taken with respect to Lebesgue measure. The derivative calculation below}
\new{shows that $h$ is smooth, so its inverse Fourier transform is rapidly decreasing.}
Now each time we take a derivative of $h$ we multiply
by a factor of \new{$-2xr^2 y$, where $r=1/(1-x^2)$ and $y=e^r$,} and also add terms from differentiating
the existing prefactors. Thus, the $s$-th derivative is $h(x)$ times a polynomial 
in \new{$y$, $x$ and $r$ of degrees at most $s$, $s$ and $2s$, respectively,}
\new{since $r'=2xr^2$ and $y'=2xr^2y$. In particular, all derivatives tend to zero at both endpoints.}
Furthermore, the sum of \new{absolute values of the} coefficients of terms \new{of degree} $s-a$ in \new{$y$}
is \new{at most} $\new{2^{s-a}(7s)^a}\binom{s}{a}$, because there are $\binom{s}{a}$ ways to choose
which steps to differentiate the prefactors\new{. Each such step preserves the degree in $y$}
\new{and contributes a factor of at most $i+2j+2\ell\leq 7s$ on a monomial $x^i y^j r^\ell$.}
Thus, \new{for $s\geq 1$ and $|x|<1$,}
\vspace{-0.1cm}
\begin{displaymath}
|h^{(s)}\new{(x)}| \leq \new{e^{-y}(\log y)^{2s}}
\new{\sum_{a=0}^s \binom{s}{a}(2y)^{s-a}(7s)^a}
\new{= e^{-y}(\log y)^{2s}(2y+7s)^s.}
\end{displaymath}
Letting \new{$z=y/s$, we have $\log y\leq \log(2s)+z$.}
\new{Since $e^{-z}(2z+7)(1+z)^2$ is bounded for $z\geq 0$, we have}
\new{$\|h^{(s)}\|_\infty\leq (O(s\log^2(2s)))^s$.}
\new{Taking $s=t$ and using the support of $h$} completes the proof.
\end{proof}

Scaling this distribution by a factor of $2/B$ we get:
\begin{corollary}[Moment Bounds for the Random Time $U$]\label{cor:U}
For every $B>0$, there exists a distribution $U$ on $\R$ with Fourier support in $[-B,B]$ 
with $\E[U^{2t}] \new{\leq} (\new{A_0 t\log^2(2t)}/B)^{2t}$
for all positive integers $t$ and an absolute constant $A_0$.
\end{corollary}

We are now ready to prove our main result:
\begin{theorem}[Moment Matching Fools Gaussian PTFs] \label{thm:main}
For $k$ a positive integer and $\eps>0$ sufficiently small,
there exists an $M = \widetilde{O}((k/\eps)^2)$ so that for 
any distribution $\mu$ that matches moments through total degree $M$ 
with $G$ and any PTF $f$ of degree at most $k$, 
we have $|\E[f(G)] - \E[f(\mu)]| < \eps$.
\end{theorem}
\begin{proof}
We apply Proposition~\ref{prop:main} with appropriate parameters. 
Firstly, we let $U$ be the distribution from Corollary~\ref{cor:U} 
(with $B$ still to be chosen). We let $\delta = \eps/2$, which allows us to take some 
$C = O(k/\eps)$ by Lemma~\ref{lem:ac}. 
We take $t$ to be a sufficiently large constant multiple 
of $\log(k/\eps)$ and let $B$ be a sufficiently large number of the form 
$B = \new{A_1 C t\log^2(2kt)} = \widetilde{O}(k/\eps)$ \new{for an absolute constant $A_1$}.
Finally, we let $M\new{=\lfloor 2B^2+2kt\rfloor+1=O((k/\eps)^2\log^6(k/\eps))}$.
Now applying Proposition~\ref{prop:main}, we find that
\begin{align*}
|\E[f(G)] - \E[f(\mu\new{)}]|
&\new{\leq} \delta + O(\eps^{3/2}) +
O\left(\sqrt{k \log(k/\eps)}\right)\new{\big((3/4)^t+\sqrt{R_t}\big)}\\
&\leq \eps/2 + \eps/4 + O\left(\sqrt{k \log(k/\eps)}\right)
\left((\eps/k)^2 + \new{\max_{1\le m\le k}}
\new{\left(\frac{12e A_0 C t\log^2(2mt)}{B}\right)^{mt}}\right).
\end{align*}
If \new{$A_1$} is large enough, \new{the base in the maximum is at most} $1/2$
\new{for every $m$, so the maximum is at most $2^{-t}\leq(\eps/k)^2$.}
\new{The last term is $o(\eps)$ uniformly in $k$,} giving our final bound of $\eps$.

\new{The same bound holds for $\mathbf{1}\{p(x)\geq 0\}$ by
complementing the strict threshold for $-p$.}

\new{Since every monomial of total degree at most $M$ involves at
most $M$ coordinates, $M$-wise independent standard Gaussians
match the required moments. This proves Theorem~\ref{thm:main-inf}
for all sufficiently small $\eps$. For larger $\eps$, we apply
the result with a fixed sufficiently small constant in place of $\eps$.}
\end{proof}

\vspace{-0.3cm}

\paragraph{Remark on Logarithmic Factors.}
A slightly more careful version of our proof gives the bound 
$M=O((k/\eps)^2\log^2(2k))$. We only sketch the modifications here.
For $\lambda=1,1/2,1/4,\ldots$, we partition $E^\pm$ into sets
$E_\lambda^\pm$ on which $p$ satisfies strong anticoncentration
with parameter $\lambda C$ but not $\lambda C/2$.
Within $E_\lambda^-$, we partition according to the magnitude
of $p$ using intervals $[a_{s-1},a_s)$, where $a_s=(1+\lambda)^s$.
Writing $w_s$ for the corresponding weights and $q_s=1+p/a_s$,
we have on $\{p\geq 0\}$ that
$
  \big(\sum_s w_s\big)^2 \leq
  2\big(\sum_s q_s^2 w_s\big)^2+
  O(1/\lambda)\sum_s q_s^6 w_s^2
$
by Cauchy--Schwarz, since $\sum_s(1-q_s^2)^2/q_s^6=O(1/\lambda)$.
Arguing as in Lemma~\ref{lem:band}, we can bound the expectation
of the right-hand side by $O(\lambda^4)\pr(G\in E_\lambda^-)$,
using the fact that, by Taylor's theorem and finite speed of
propagation, at any fixed time $u$ the corresponding wave functions
have overlap at most $O(1+C|u|)$.
For this, we take $U$ with density proportional to
$\prod_{j=1}^{3k+1}(\sin(ACu/j)/(ACu/j))^2$
for a sufficiently large absolute constant $A$, giving
$B=O(C\log(2k))$ and $\E[U^{2m}]^{1/(2m)}=O(m/(AC))$
for $1\leq m\leq 3k$.
Finally, in Proposition~\ref{prop:main}, we apply Cauchy--Schwarz
separately to each pair of pieces, using the above bound for
the smaller $\lambda$ and complementing $f$ if necessary.
Since $\pr(G\in E_\lambda^\pm)=O(k/(\lambda C))$ by
Lemma~\ref{lem:ac}, summing over all pairs gives a total
error of $O(k/C)$, as desired.

\paragraph{AI Statement.}
The results of this paper were obtained on November 20, 2026,
with the assistance of ChatGPT (GPT-6 Pro) under the authors' direction.
The authors subsequently developed the simplified argument presented
here and wrote the paper, with an emphasis on isolating the key ideas
and explaining their connections to prior work. 

\paragraph{Independent Work.} 
In independent work, \cite{AC26} report a similar result.

\bibliography{allrefs}
\bibliographystyle{halpha-abbrv}

\end{document}